# Ultrafast all-optical chiral control of an atomically thin lens

Marios Maimaris[1,†], Andrea Schirato[1,2,†], Qitong Li[3,†], Giulia Crotti[1], Mert Akturk[1], Joao Paulo Berenguer[3], Fang Liu[4], Giuseppe Strangi[5,6], Giuseppe Della Valle[1,7], Giulio Cerullo[1,7], Mark L. Brongersma[3,*], Margherita Maiuri[1,*]

[1] Dipartimento di Fisica, Politecnico di Milano, Milan, 20133, Italy.

[2] Department of Physics and Astronomy, Rice University, Houston, TX 77005, USA.

[3] Geballe Laboratory for Advanced Materials, Stanford University, Stanford, CA 94305, USA.

[4] Department of Chemistry, Stanford University, Stanford, CA 94305, USA.

[5] Department of Physics, NLHT Lab - University of Calabria and CNR-NANOTEC Istituto di Nanotecnologia, Rende, 87036, Italy.

[6] Department of Physics, Case Western Reserve University, 2076 Adelbert Rd, Cleveland, OH 44106, USA.

[7] Istituto di Fotonica e Nanotecnologie – Consiglio Nazionale delle Ricerche, Milan, 20133, Italy.

[†] These authors contributed equally to this work.

[*] Corresponding authors: brongersma@stanford.edu, margherita.maiuri@polimi.it

## Abstract

**Excitonic materials offer a route to dynamic and chiral flat optics in which the intrinsic electronic dynamics of the constituent material provide additional control over geometrically defined optical functions. Monolayer transition-metal dichalcogenides are especially attractive in this context, as their resonances combine strong optical dispersion and femtosecond dynamics with helicity-dependent light-matter interactions. Here, we show that nonequilibrium exciton and valley dynamics in monolayer $WS_2$ directly control the focusing response of an atomically thin zone-plate lens. Using femtosecond pump–probe microscopy, we resolve reversible changes in focusing efficiency on sub-picosecond timescales. B-exciton excitation produces a spectrally selective modulation that reverses sign across the A-exciton resonance, approaching 30% in magnitude at a pump fluence of 10 $\mu J\ cm^{-2}$. A nonequilibrium model, constrained by transient absorption spectroscopy and coupled to full-wave simulations, reveals that the response arises predominantly from the dispersive component of the photoinduced excitonic susceptibility. Circularly polarised excitation further imprints valley selectivity onto the focusing response, producing transient focusing circular dichroism that decays within 1 ps, consistent with rapid valley depolarisation. These results establish a route to ultrafast chiral flat optics, in which the dynamics of an excitonic material impart spectral, temporal and helicity-dependent tunability to a geometrically encoded optical function.**

# Introduction

Flat optical elements enable compact control of light by encoding optical functions into quasi-planar structures that shape the amplitude, phase and polarisation of electromagnetic fields down to the nanoscale[1,2] . In metasurfaces and diffractive optical elements, these functions are typically determined by the geometry and spatial arrangements of the patterned structures, enabling ultrathin lenses, beam-steering elements and polarisation optics[3,4]. Chiral flat optics extends this functionality by introducing helicity-selective control of light, enabling circular-polarisation discrimination, chiral imaging, and helicity-dependent wavefront shaping[5–7] . In most chiral metasurfaces and metalenses, however, helicity selectivity is encoded structurally through the geometry and orientation of the constituent meta-atoms[8], with active implementations providing subsequent dynamic modulation[9,10], including on ultrafast timescales[11–13]. A complementary approach separates the origin of the chiral response from the geometry that defines the optical function, by exploiting materials whose optical susceptibility is itself helicity dependent. In such a platform, the nanostructure can encode the desired wavefront, while the internal degrees of freedom of the material allow its chiral response to be controlled dynamically[14].

Monolayer transition-metal dichalcogenides (1L-TMDs) provide an ideal platform for implementing this approach at the atomic-thickness limit[15–18]. Their visible optical response is dominated by tightly bound excitons that remain stable at room temperature and generate strong light-matter interaction despite the sub-nanometre material thickness[19]. These resonances produce large, spectrally structured variations of both absorption and refractive index, thereby shaping the amplitude and phase of scattered fields, even in an atomically thin layer [15,20]. The exciton energy, oscillator strength and linewidth can be tuned by electrostatic doping, dielectric environment, strain and optical excitation[21–30]. Under photoexcitation, exciton–exciton and exciton–carrier interactions, phase-space filling, excitation-induced dephasing, band-gap renormalisation and subsequent carrier and lattice relaxation reshape the excitonic resonance on femtosecond-to-picosecond timescales[26–30]. Moreover, valley-contrasting optical selection rules in 1L-TMDs couple opposite light helicities to excitonic transitions at the $K$ and $K'$ valleys, introducing helicity and valley polarisation as intrinsic degrees of freedom of the material response[31–33]. Optically induced valley polarisation breaks time-reversal symmetry, providing a mechanism for helicity-selective light-matter interactions that is fundamentally distinct from structural chirality. TMDs therefore offer the possibility of combining a geometrically defined optical function with a chiral response that is generated and controlled through the nonequilibrium state of the material itself.

The potential of excitonic material resonances for flat optics has been established in TMD-based mirrors, modulators and gratings, as well as in optical elements for beam steering and image processing[34–40]. In particular, 1L-$WS_2$ zone-plate lenses (ZPLs) have shown that the focusing efficiency can inherit the strong spectral dependence of the excitonic susceptibility and can be actively tuned through electrical gating[41] or temperature[42], indicating a potential direct link between the optical response of the monolayer and the optical function of the device. More recently, the excitonic enhancement of second-harmonic generation in TMDs has been exploited to demonstrate ultrafast modulation of the focused second-harmonic signal in a nonlinear ZPL[43]. These advances highlight the potential of excitonic lenses for active and ultrafast flat optics. However, a distinct opportunity arises when the excitonic resonance itself provides the linear optical response underlying the optical function. In this case, driving the resonance out of equilibrium would make the device response directly sensitive to the evolving susceptibility of the material, while valley-selective excitation could additionally imprint a transient helicity dependence onto that function. The extent to which femtosecond exciton and valley dynamics of a 1L-TMD can be exploited to control both the focusing efficiency and helicity selectivity of an atomically thin optical element remains largely unexplored.

Here we show that the nonequilibrium excitonic response of $WS_2$ directly controls the focusing efficiency of a 1L-$WS_2$ ZPL, while valley-selective excitation introduces an ultrafast chiral control parameter. Using two-colour femtosecond pump-probe microscopy, we image the focal plane and follow the lens response with sub-picosecond resolution. B-exciton excitation induces a reversible modulation of the focusing efficiency near the A exciton, with recovery governed by the relaxation of nonequilibrium excitons and carriers. By tuning the probe wavelength, we observe a spectrally selective response in which the focusing efficiency is transiently enhanced or quenched, with a sign reversal across the A-exciton resonance. A model linking the transient $WS_2$ susceptibility to the finite-aperture scattering response of the lens shows that the focusing dynamics are governed predominantly by the dispersive component of the photoinduced optical response, rather than by transient absorption alone. We then exploit the valley-selective optical response of $WS_2$ through circularly polarized excitation near the A resonance. This induces a helicity dependence of the focusing efficiency and a transient focusing circular dichroism that disappears within approximately 1 ps, consistent with rapid valley depolarisation through intervalley scattering. Whereas helicity selectivity in conventional chiral metasurfaces is encoded by the nanostructure, here the chiral focusing response is photoinduced transiently by the optically driven valley polarisation of the constituent monolayer, while the lens geometry remains unchanged. These results establish the spectral, temporal and valley degrees of freedom of an excitonic resonance as ultrafast control parameters of an atomically thin optical element, extending dynamic flat optics beyond purely geometrical design.

## Results and Discussion

Figure 1a shows the atomically thin lens investigated in this work. It consists of a ZPL patterned directly into a 1L-$WS_2$ flake transferred onto a fused silica substrate (see Fig. S1 for an optical microscope image). The device was fabricated by electron-beam lithography and reactive-ion etching (see Methods) with the patterned geometry and monolayer character of the $WS_2$ ZPL confirmed by photoluminescence microscopy (Supplementary Note S1, Fig. S2). The measured reflectivity contrast spectrum of the 1L-$WS_2$ flake relative to the substrate, defined as $(R_{\mathrm{WS_2}} - R_{\mathrm{sub}})/R_{\mathrm{sub}}$ and shown in Fig. 1b (dotted line), exhibits the characteristic excitonic response of 1L-$WS_2$, with the B- and A-exciton resonances centred at 515 nm (~2.4 eV) and 615 nm (~2 eV), respectively.

We describe this response through the complex susceptibility, $\chi(\lambda) = \chi'(\lambda) + i\chi''(\lambda)$, modelled as a sum of Lorentzian excitonic contributions (Figs. 1c and S3)[42]. Transfer-matrix calculations for the monolayer on glass[44] reproduce the measured reflectivity spectrum (solid line, Fig. 1b), confirming that the patterned structure preserves the excitonic optical response of $WS_2$. In the optically thin regime, transmission, absorption, and reflectivity contrast are governed, to leading order, by the absorptive component of the material response, accounting for the close correspondence between the reflectivity spectrum and $\chi''(\lambda)$ in Figs. 1b-1c.

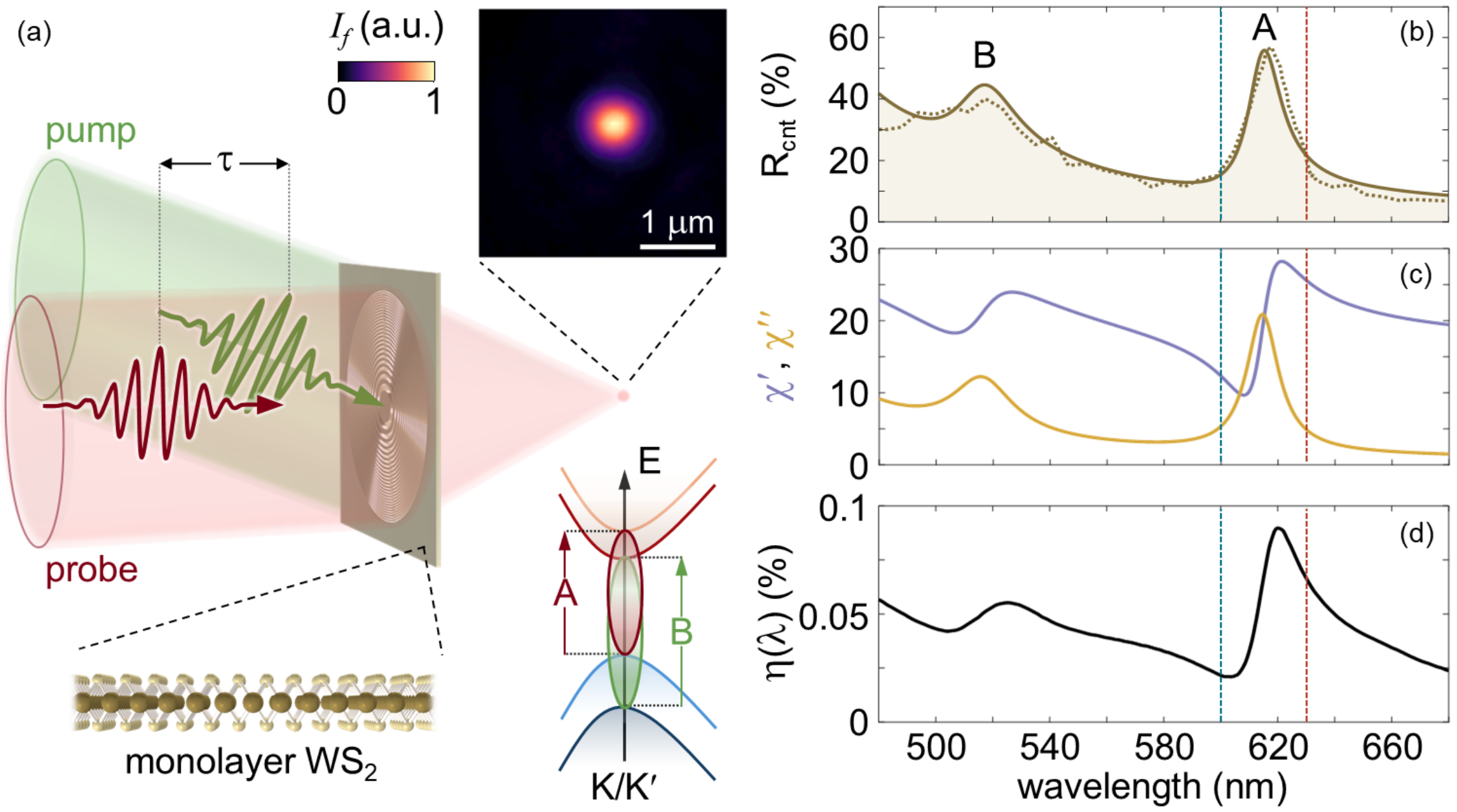

***Fig. 1 | Atomically thin zone plate lens and all-optical control scheme. a)*** *Illustration of the 1L-$WS_2$ ZPL, designed for a focal distance of 125 μm at a wavelength of 615 nm. Under ultrafast photoexcitation, a 100-fs pump pulse (green), resonant with the $WS_2$ B exciton, modifies the monolayer excitonic response, resulting in a time- and wavelength-dependent focusing efficiency $\eta(\lambda,\tau)$. Insets show the monolayer crystal structure (bottom left), the A- and B-exciton transitions at the degenerate K/K′ valleys (bottom right), and the (normalised) focal intensity distribution $I_f$ measured at 630 nm under unperturbed conditions (top right).* ***b)*** *Measured (dotted line) and calculated reflectivity contrast $R_{cnt}$ (solid line) of the monolayer $WS_2$ on fused silica in the steady state.* ***c)*** *Real (purple) and imaginary (yellow) parts of the monolayer complex susceptibility $\chi(\lambda)$ of 1L-$WS_2$.* ***d)*** *Calculated static focusing efficiency $\eta(\lambda)$ of the $WS_2$ ZPL. Vertical dashed lines indicate the probe-beam wavelengths used to interrogate the system, $\lambda = 600$ nm (blue) and $\lambda = 630$ nm (red).*

The ZPL comprises concentric $WS_2$ rings with an outer diameter $D_{ZPL} = 250$ μm and is designed for a focal length of 125 μm at the A exciton resonance ($\lambda = 615$ nm). The $WS_2$-covered and etched regions establish the optical contrast that coherently scatters the incident field into the focal spot. In the thin-sheet limit, the patterned monolayer develops an induced polarisation $P = \varepsilon_0 \chi E_i$, where $\varepsilon_0$ is the vacuum permittivity and $E_i$ is the local driving field, and re-radiates into the focal mode $E_f$. The latter can be written schematically as $E_f \propto H(\lambda)\chi(\lambda)$, where $H$ is the field-transfer function determined by the ZPL spatial pattern and propagation terms, while $\chi(\lambda)$ describes the material response (see Supplementary Note S2). The corresponding focusing efficiency therefore scales as $\eta(\lambda) \propto I_f \propto |E_f|^2 \propto |H(\lambda)|^2|\chi(\lambda)|^2$, highlighting the joint roles of device geometry and excitonic susceptibility in determining the optical function.

To quantify the diffraction response of the finite-aperture device, we performed full-wave electromagnetic simulations using a 2D representation (transverse cross-section) of the experimental ZPL geometry, with the measured values of ring widths and spacings. Details on the numerical model and the underlying approximation are reported in Supplementary Note S2. The calculated focusing efficiency $\eta(\lambda)$, shown in Fig. 1d (see also Fig. S4), exhibits pronounced spectral structure around both excitonic resonances, with the strongest response near the A exciton. Its spectral shape reflects the squared magnitude of the complex excitonic susceptibility, consistent with the thin-sheet dependence, $\eta(\lambda) \sim |\chi(\lambda)|^2 = \chi'(\lambda)^2 + \chi''(\lambda)^2$. The contributions of the real and imaginary components of $\chi$ can be understood in terms of the phase and amplitude contrasts between $WS_2$-covered and etched regions that underlie the ZPL interference mechanism. To leading order (see Supplementary Note S2), the amplitude contrast scales as $C_{\mathrm{A}} \propto \chi''(\lambda)$, whereas the phase contrast scales with the dispersive response, $C_{\varphi} \propto \chi'(\lambda)$. Thus, unlike the monolayer transmission, which is predominantly sensitive to the absorptive response $\chi''$, the focusing efficiency depends on both components of the complex susceptibility. Their relative roles were assessed through full-wave simulations in which either the real or the imaginary component of the susceptibility is selectively retained (Fig. S5). The $\chi'$-only calculation closely reproduces the full focusing spectrum, whereas the $\chi''$-only calculation yields a predominantly absorptive response that does not reproduce the characteristic asymmetric spectral profile. Such behaviour can be rationalised by noting that, over most of the spectral range considered, the large non-resonant background, alongside the strong exciton dispersion, produces $\chi' > \chi''$ (Fig. S6), so that the phase contrast associated with the real part of the susceptibility exceeds the amplitude contrast associated with absorption.

The dependence of the focusing efficiency on the excitonic susceptibility provides a natural route to ultrafast all-optical control of the ZPL. Femtosecond photoexcitation drives 1L-$WS_2$ out of equilibrium, producing strong optical nonlinearities associated with the evolving exciton and carrier populations[26,28,45,46] and a corresponding time-varying susceptibility $\chi(\lambda,\tau) = \chi_0(\lambda) + \Delta\chi(\lambda,\tau)$. For small perturbations, these photoinduced changes translate directly into a modulation of the focusing efficiency, expressed (see Supplementary Note S2) as $\Delta\eta/\eta_0 \simeq 2\left(\chi_0'\Delta\chi' + \chi_0''\Delta\chi''\right) / |\chi_0|^2$. This expression highlights that (i) within the thin-sheet approximation, $\Delta\eta/\eta_0$ does not depend on $H(\lambda)$, i.e., on the lens geometry or the illumination; and (ii) while both absorptive ($\Delta\chi''$) and dispersive ($\Delta\chi'$) nonlinearities contribute to the dynamic response, the large static dispersive response $\chi_0'$ over the spectral region considered gives greater weight to $\Delta\chi'$. The positive non-resonant background then acts as an intrinsic reference scattering amplitude, analogous to a local oscillator, ensuring that, when the dispersive contribution dominates, the sign of $\Delta\eta/\eta_0$ directly reflects that of $\Delta\chi'$.

To resolve these modulations on their intrinsic ultrafast timescales, we implemented an all-optical control scheme based on femtosecond time-resolved pump-probe microscopy (see Supplementary Note S3 and Fig. S7). A 100-fs pump pulse centred at 515 nm, resonant with the B exciton and focused onto the sample with a $1/e^2$ intensity diameter of 250 μm, acts as the control pulse (green in Fig. 1a), while a collimated 100-fs probe pulse (red in Fig. 1a), with a $1/e^2$ intensity diameter of 600 μm, illuminates the ZPL with a nearly uniform spatial intensity profile and generates a focal spot with a measured full width at half maximum (FWHM) of ~550 nm. The focal plane is imaged onto a CMOS camera using a high-magnification objective and tube lens, allowing us to record the focal-spot intensity profile as a function of the time delay $\tau$ between the pump and probe pulses. Two narrowband pulses (~10-nm bandwidth), centred at 600 nm and 630 nm (blue and red vertical lines, respectively, in Figs. 1b-1d), interrogate two opposite sides of the A-exciton resonance. A long-pass filter is placed immediately before the CMOS camera to suppress residual pump light. At each time delay, the pump is periodically blocked with a mechanical chopper to acquire focal-plane images with and without photoexcitation. Their difference isolates the photoinduced change in the ZPL focusing response and defines the normalised differential focusing efficiency as $\Delta\eta/\eta_0 = (\text{counts}_{\text{ON}} - \text{counts}_{\text{OFF}}) / \text{counts}_{\text{OFF}}$, where ‘on’ and ‘off’ refer to the presence and absence of the pump pulse (see Supplementary Note S4, Figs S8-S9).

We initially verified that photoexcitation produces a reversible and spectrally selective modulation of the ZPL focusing efficiency (Supplementary Note S5, Fig. S10). At a fixed delay of 500 fs, the modulation is positive at 600 nm and negative at 630 nm, with a sign reversal across the A-exciton resonance. The response remains linear up to a pump fluence of ≈20 $\mu J/cm^2$, before saturating (Supplementary Note S5, Fig. S11). We therefore used a pump-pulse fluence of 10 $\mu J/cm^2$ for the time-resolved measurements, ensuring operation in the linear excitation regime. At this fluence, the incident photon density is approximately $2.6 \times 10^{13}$ $cm^{-2}$, corresponding to an absorbed photoexcitation density of $\sim 1.5 \times 10^{12}$ $cm^{-2}$, as estimated from the B-exciton absorbance (~ 6 %)[19] , well below the $\sim 1.1 \times 10^{14}$ $cm^{-2}$ reported for the exciton Mott transition in 1L-$WS_2$ [45]. This density is of the same order as the carrier-density modulation accessed by electrostatic gating in ref.[41], for which comparable changes in focusing efficiency were reported.

Under these conditions, the pump pulse, resonant with the B exciton, drives the 1L-$WS_2$ into a transient nonequilibrium state, described by the time-dependent susceptibility $\chi(\lambda,\tau)$. Its evolution reflects the ultrafast relaxation of photoexcited excitons and carriers, and their coupling to the lattice. Within the framework established above, these changes are directly converted into a time-dependent focusing efficiency $\eta(\lambda,\tau) \propto |H(\lambda)|^2|\chi(\lambda,\tau)|^2$. The delayed probe pulse therefore tracks directly how the evolving nonequilibrium optical response of $WS_2$ reconfigures the ZPL focusing function on ultrafast timescales.

Figure 2a shows the differential focal-plane intensity profiles for the 600-nm (left) and 630-nm (right) probe pulses at selected delays. The corresponding pump-on and pump-off focal spot images used to extract the differential maps are reported in Supplementary Note S5, Figs. S12 and S13. At 600 nm, the focal spot brightens under optical excitation, which enhances the focal intensity and produces a positive differential signal. In contrast, at 630 nm, photoexcitation quenches the focal intensity, resulting in a negative differential signal and a dimmer focal-plane image. Movies showing the temporal evolution of the focal spot up to 300 ps are provided as Supplementary Movies 1-2. Further focal-spot profile analysis (Supplementary Note S5, Fig. S14) shows that its FWHM remains essentially unchanged throughout the measured dynamics. This indicates that photoexcitation primarily changes the focusing efficiency rather than the focal spot shape.

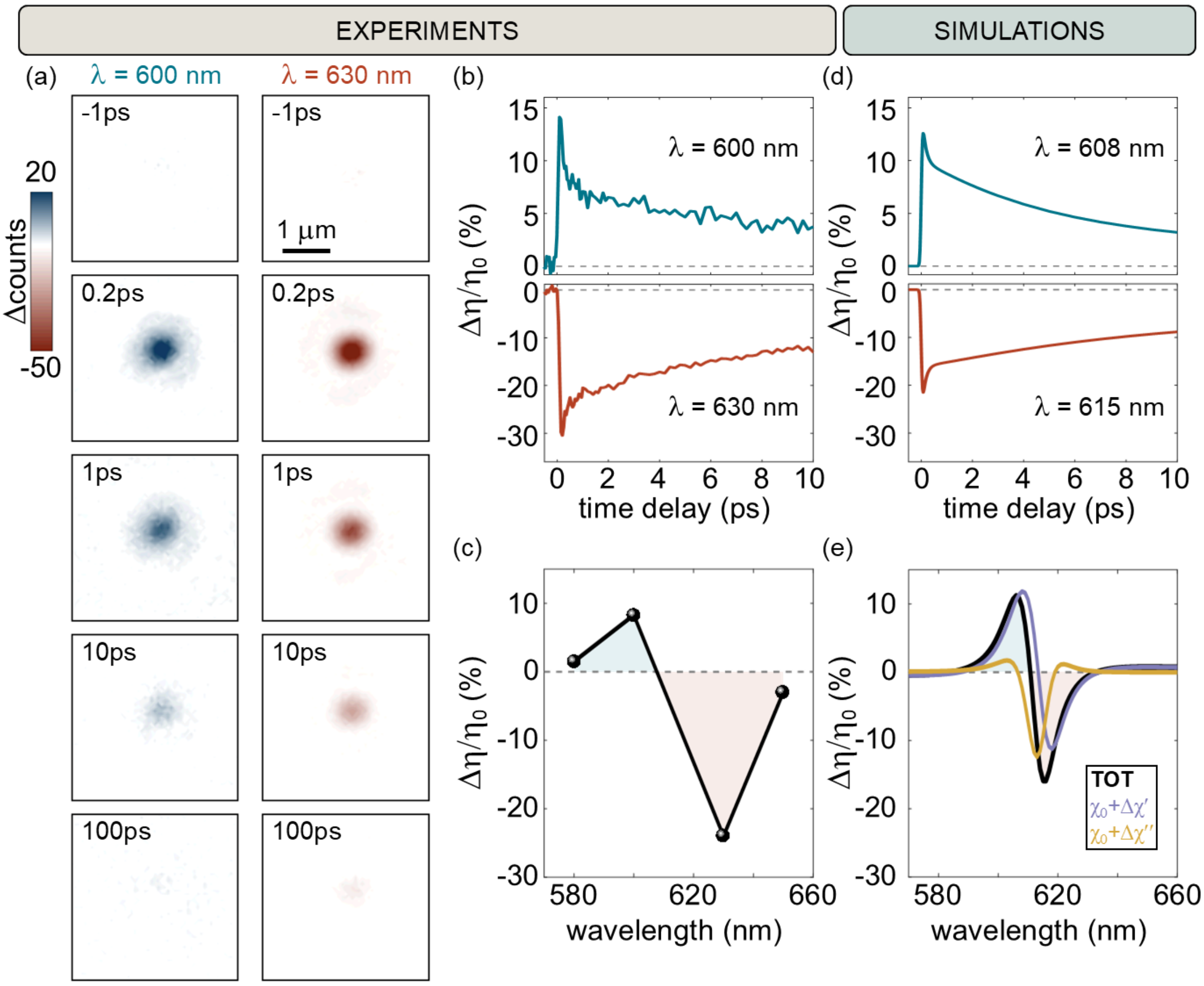

***Figure 2 | Ultrafast all-optical control of the lens focusing efficiency. a)*** *Differential focal spot profiles at selected pump-probe time delays for probe wavelengths of 600 nm (left panels, blue) and 630 nm (right panels, red), showing transient enhancement and quenching of the focusing response, respectively. From top to bottom, $\tau$ = -1 ps, 0.2 ps, 1 ps, 10 ps, 100 ps.* ***b)*** *Measured dynamics of the normalised differential focusing efficiency, $\Delta\eta/\eta_0$, at 600 nm (top) and 630 nm (bottom).* ***c)*** *Measured normalised differential focusing efficiency spectra at $\tau$ = 500 fs.* ***d)*** *Simulated dynamics of $\Delta\eta/\eta_0$ at 608 nm (top) and 615 nm (bottom).* ***e)*** *Simulated normalised differential focusing efficiency spectra at $\tau$ = 500 fs. The modulated response (black) is further disentangled into contributions obtained by considering only the real (purple) or imaginary (yellow) component of the photoinduced change in the $WS_2$ optical response.*

The corresponding temporal traces of the normalised differential focusing efficiency $\Delta\eta(\lambda,\tau)/\eta_0(\lambda)$, obtained by integrating the differential focal-spot profiles, are shown in Fig. 2b. At both wavelengths, the photoinduced modulation exhibits an ultrafast onset and reaches its maximum absolute amplitude ~200 fs after excitation. The modulation exceeds 30% at 630 nm and approaches 15% at 600 nm, despite the relatively low pump fluence. These modulation depths are comparable to those previously obtained by electrical gating[41], but are achieved here on ultrafast timescales. This fast response is followed by a multi-exponential recovery on the picosecond timescale, with a weak (~2% after ~300 ps) longer-lived component, which is more pronounced at 630 nm (see Supplementary Note S5, Fig. S15). The opposite signs of the modulation are maintained throughout the measured temporal range. Given the pulse duration (~100 fs), for delays shorter than approximately 150 fs, the response is influenced by the cross-correlation between the pump and probe pulses, whereas the subsequent evolution reflects the transient optical response of the photoexcited monolayer. The spectral dependence of the modulation is summarised in Fig. 2c, which shows $\Delta\eta(\lambda,\tau)/\eta_0(\lambda)$ at a fixed delay of 500 fs. The response changes sign across the A exciton, from positive on its high-energy side to negative at lower energies, and remains non-zero over a broad spectral range around the excitonic peak. The spectral dependence of the modulation was further confirmed on a similar 1L-$WS_2$ ZPL designed for a focal length of 250 μm (see Supplementary Note S5, Figs. S16 and S17), exhibiting the same bisignate modulation across the A-exciton peak. This is consistent with the fact that the modulation exploits the excitonic resonances, an intrinsic property of the material. Accordingly, ZPLs made of the same material demonstrate equivalent modulation behaviour and dynamics (see Fig. S18), even though their geometry differs.

To further demonstrate that the sign-reversible response is a general consequence of the excitonic dispersion, we performed additional measurements tuning the probe pulse around the B-exciton resonance. Under A-exciton-resonant excitation at 620 nm, the focal intensity increases for a probe centred around 500 nm and decreases at a 530-nm probe wavelength (Supplementary Note S5, Fig. S19), reproducing the same sign reversal across the B-exciton resonance. These observations establish a general excitonic mechanism by which ultrafast changes of the complex susceptibility of $WS_2$ translate into reversible, spectrally selective modulations of the ZPL focusing efficiency.

To determine the physical origin of these focusing dynamics, we developed a phenomenological model of the nonequilibrium optical response of 1L-$WS_2$. The model tracks the ultrafast evolution of photoexcited effective exciton and carrier populations, together with the lattice temperature, through coupled rate equations adapted from previous reports [46,47]. These dynamical variables are then mapped onto the energies, oscillator strengths and linewidths of Lorentzian resonances representing the A- and B-exciton contributions to the $WS_2$ susceptibility. The resulting time-dependent response accounts phenomenologically for exciton energy shifts and changes in oscillator strength and linewidth associated with the mechanisms governing the ultrafast photoinduced optical nonlinearities in 1L-$WS_2$, including excitation-induced dephasing, phase-space filling, band-gap renormalisation and lattice heating[48]. The calculated $\Delta\chi(\lambda,\tau)$ was first validated against transient absorption (TA) spectroscopy measurements performed on the ZPL. The model reproduces the main spectro-temporal features of the experimental TA response, providing a physically constrained reconstruction of the nonequilibrium complex susceptibility. This time- and wavelength-dependent response was finally used as input to the full-wave electromagnetic model of the ZPL to calculate the transient focusing efficiency (see Supplementary Note S6).

The simulated dynamics of $\Delta\eta(\lambda,\tau)/\eta_0(\lambda)$ are reported in Fig. 2d, for probe wavelengths of 608 nm and 615 nm, selected close to the positive and negative extrema of the calculated modulation spectrum (Fig. 2e), respectively. These values slightly differ from the experimental probe wavelengths owing to the narrower spectral features of the calculated nonequilibrium response, also apparent in the corresponding TA spectra (Supplementary Note S6). The model reproduces the opposite signs of the two experimental traces and their temporal evolution, although quantitative differences in absolute modulation amplitudes remain. Based on the analytical expression introduced above, the measured 30% reduction in focusing efficiency at 630 nm corresponds to a decrease in the real part of the susceptibility of approximately 15% of its equilibrium value, an estimate comparable in magnitude to the dispersive modulation reconstructed from TA spectroscopy (see Supplementary Note S6). The remaining quantitative differences may arise from the reduced phenomenological description of the nonequilibrium excitonic response, as well as from the electromagnetic effects beyond the leading-order thin-sheet approximation that are not fully captured by our 2D cylindrical representation of the experimental ZPL.

The simulations further allow us to rationalise the sign reversal in the transient focusing response. At both 600 nm and 630 nm, the measured and calculated differential transmission ($\Delta T/T$) signals are negative (see TA maps in Figs. S20–S23), despite the opposite signs of the corresponding focusing modulations. The transient focusing response therefore cannot be inferred from changes in absorption alone, consistent with the phase-sensitive operating regime established in Fig. 1. This conclusion is supported by the decomposition of the simulated $\Delta\eta(\lambda,\tau)/\eta_0(\lambda)$ at $\tau = 500$ fs (black trace, Fig. 2e), by disentangling the contributions that arise from the dispersive (purple) or absorptive (yellow) photoinduced modulation. When only the dispersive change, $\Delta\chi'$, is retained, the calculation closely reproduces the full nonequilibrium response and its characteristic sign reversal across the A exciton. In contrast, retaining only the absorptive component, $\Delta\chi''$, produces a mostly negative modulation that becomes comparable in magnitude to the dispersive contribution close to resonance, but does not reproduce the observed spectral reshaping of $\Delta\eta(\lambda,\tau)/\eta_0(\lambda)$. Photoexcitation broadens and shifts the A-exciton resonance, resulting in a dispersive modulation of opposite signs on the two sides of the resonance, with $\Delta\chi' > 0$ at 600 nm and $\Delta\chi' < 0$ at 630 nm. The ultrafast sign reversal of the focusing efficiency therefore reflects the transient dispersive reshaping of the excitonic resonance of $WS_2$, with only a secondary contribution from the absorptive counterpart. Within this picture, the simulated focal-spot FWHM remains unchanged (Fig. S24), supporting the experimental observation that the pump pulse predominantly modulates the excitonic scattering strength of the $WS_2$ rings, without appreciably distorting the focal spot.

Our model also provides a physical interpretation of the different temporal components observed in Figs. 2b and 2d. At early times, the ultrafast onset of the modulation is captured by the build-up of the effective excitonic population, accounting for fast changes in the excitonic linewidth, oscillator strength and energy through contributions associated with excitation-induced dephasing and phase-space filling[48]. On sub-picosecond to few-picosecond timescales, the evolution of the optical response is further described by an effective population of charge carriers, introduced to phenomenologically account for relaxation pathways of the initial excitonic population, including ultrafast exciton dissociation[46,47,49]. The associated contribution to the susceptibility describes additional shifts and broadening of the exciton resonances, consistent with band-gap renormalisation[48]. At longer delays, from several picoseconds onwards, the residual modulation is reproduced by a rise in lattice temperature followed by thermal relaxation through heat exchange with the surrounding environment, consistent with previous interpretations of long-lived photoinduced optical nonlinearities in 1L-TMDs[48].

Although phenomenological, this sequence of exciton-, carrier-, and lattice-mediated contributions captures the measured dynamics of the focusing efficiency at both probe wavelengths over the full temporal range investigated, while also reproducing the main spectro-temporal features of the broadband TA spectroscopy measurements (Figs. S20-S23).

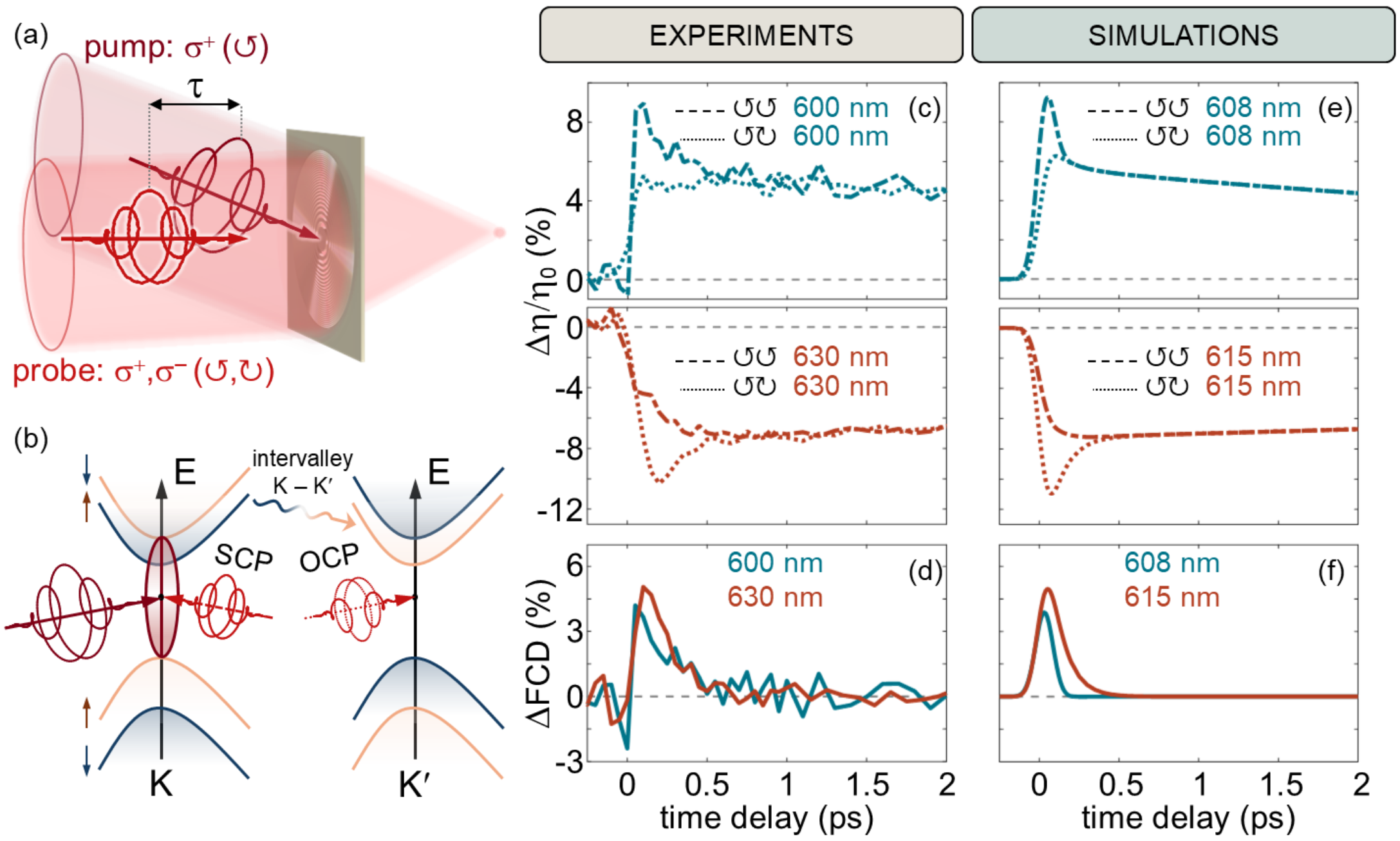

***Figure 3 | Valley dynamics induce ultrafast circular dichroism in an atomically thin lens. a, b)*** *Illustrations of the helicity-resolved all-optical control scheme (a) and of the corresponding optical transitions at the energy-degenerate but momentum-inequivalent $K$ and $K'$ valleys interrogated by the same (SCP) and opposite circular polarisation (OCP) of the probe relative to the pump (b).* ***c)*** *Measured dynamics of the helicity-resolved differential focusing efficiency for pump/probe wavelengths of 620/600 nm (top, blue) and 600/630 nm (bottom, red), for same (dashed) and opposite (dotted) circular polarisations between pump and probe pulses.* ***d)*** *Measured dynamics of the transient focusing circular dichroism $\Delta FCD$ at 600 nm (blue) and 630 nm (red), vanishing within 1 ps as intervalley scattering depolarises the valleys.* ***e)*** *Simulated dynamics of the helicity-dependent $\Delta\eta/\eta_0$ at 608 nm (top) and 615 nm (bottom) for same (dashed) and opposite (dotted) relative helicities.* ***f)*** *Simulated $\Delta FCD$ at 608 nm (blue) and 615 nm (red).*

A distinctive capability of all-optical control is that the pump field can transfer spin angular momentum as well as energy, introducing helicity as an additional degree of freedom. In monolayer TMDs, broken inversion symmetry gives rise to valley-contrasting optical selection rules, allowing circularly polarised light of opposite helicities to selectively couple to excitonic transitions at the energy-degenerate $K$ and $K'$ valleys (Fig. 3b). We exploited this property in the $WS_2$ ZPL to investigate whether a valley-polarised nonequilibrium population can imprint a transient helicity dependence on the focusing response. To this end, we performed helicity-resolved measurements using pump and probe pulses with either the same (SCP) or opposite (OCP) circular polarisations, with the pump pulse now tuned near-resonantly to the A exciton (Fig. 3a). Comparing the two helicity configurations probes the dynamics of the valley-selective optical response and its influence on the ZPL focusing efficiency. Circularly polarised excitation at the A resonance directly creates a valley-polarised population, whose depolarisation can be tracked on sub-picosecond timescales, as intervalley scattering progressively erases the initial $K/K'$ imbalance[31,32].

Figure 3c shows the helicity-resolved differential focusing efficiency. As both excitation and probing now target the same excitonic resonance, the pump and probe wavelengths are slightly detuned from one another to prevent residual pump light from contaminating the measured signal. Specifically, pump wavelengths of 620 nm and 600 nm are used for probing at 600 nm and 630 nm, respectively, keeping the excitation fluence at 10 $\mu J/cm^2$. At a 600 nm probe wavelength (top, blue traces), the same-helicity configuration (dashed line) exhibits a pronounced ultrafast increase in $\Delta\eta/\eta_0$, whereas this ultrafast component is suppressed for opposite helicities (dotted line). At 630 nm probe (bottom, red traces), the strongest ultrafast modulation is instead observed for opposite helicities (dotted line), resulting in a more pronounced transient reduction in focusing efficiency. Despite the opposite signs of the focusing modulation at the two probe wavelengths, the resulting helicity contrast has the same sign in both cases. These distinct helicity-dependent dynamics open a sub-picosecond temporal window of non-zero focusing circular dichroism, defined as $\Delta \mathrm{FCD} = \frac{\Delta\eta}{\eta_0} \circlearrowleft\circlearrowleft - \frac{\Delta\eta}{\eta_0} \circlearrowleft\circlearrowright$, which decays within 1 ps (Fig. 3d), well before the complete relaxation of the system. The focusing circular dichroism quantifies the difference in the photoinduced modulation of the focusing efficiency for opposite probe helicities at a fixed pump helicity. It thus represents a helicity-dependent response of the optical device that can arise from both the dispersive and absorptive components of the valley-dependent susceptibility. The loss of dichroism on this timescale is consistent with rapid valley depolarisation mediated by intervalley scattering, driven primarily by exchange interactions [31,32]. Thus, resonant photoexcitation at the A exciton converts a short-lived valley-selective response of $WS_2$ into a sub-picosecond helicity-dependent modulation of the ZPL focusing efficiency. The smaller peak modulations observed in Fig. 3c (~ +9% and ~ −10%) compared with those obtained under resonant excitation of the B exciton can be attributed to the lower absorbance at the pump wavelengths, which are detuned from the A-exciton resonance, resulting in a reduced photoexcitation density. A markedly different behaviour is observed when resonantly exciting the B exciton while probing around the A-exciton resonance (Fig. S25). At both probe wavelengths, the same- and opposite-helicity configurations display nearly identical dynamics, with no appreciable transient focusing circular dichroism. This observation is consistent with the substantial suppression of the A-exciton valley polarisation during relaxation from the B exciton, resulting in a weak valley-selective ultrafast response.

The helicity-dependent measurements are reproduced by extending the nonequilibrium model to include valley-selective modifications of the A-exciton response. All coefficients governing the helicity-independent susceptibility were inherited from the model of the linearly polarised TA measurements, while the additional, helicity-selective parameters were constrained by helicity-resolved TA spectroscopy (see Supplementary Note S7), with the same valley-dependent contribution entering the two helicity configurations with opposite signs. The simulated differential focusing efficiencies were evaluated at the same probe wavelengths as in Fig. 2d (608 nm and 615 nm). The simulations reproduce the opposite signs and distinct ultrafast dynamics observed experimentally for the same- and opposite-helicity configurations (Fig. 3e). The corresponding ΔFCD also captures the sub-picosecond evolution of the photoinduced focusing circular dichroism (Fig. 3f). Circularly polarized excitation introduces additional valley-selective nonlinearities associated with coherent optical Stark-like shifts[50,51], many-body excitonic interactions[52–54], and intervalley depolarisation[51]. Rather than accounting for these microscopic pathways individually, our model represents their optical signatures phenomenologically through a valley-dependent contribution to the excitonic susceptibility, together with a coherent contribution around pump-probe temporal overlap (see Supplementary Note S7). Despite its phenomenological nature, the model captures the characteristic same- and opposite-helicity focusing dynamics and their relation to the corresponding helicity-resolved TA maps (Fig. S26). Consistent with the phase-sensitive mechanism established above, the focusing modulation remains governed by the dispersive component of the photoinduced response. For the same-helicity configuration, the early-time TA signal (Fig. S26) exhibits a pronounced blue-shifted A-exciton line shape. Previous studies of 1L-$WS_2$ have associated analogous behaviour with a valley-selective coherent optical-Stark response strongly modified by excitonic Coulomb interactions[51], while microscopic calculations in related TMDs have identified competing intravalley many-body contributions to the excitation-induced energy renormalisation[55]. In our phenomenological description, this spectral feature is represented by an optical-Stark-like blue shift of the A exciton. On the low-energy side of the resonance, around 630 nm, this contribution produces the delayed onset observed in the same-helicity focusing efficiency. In contrast, the opposite-helicity TA signal (Fig. S26) displays a markedly different spectral structure, consistent with the strong intervalley correlations reported in helicity-resolved spectroscopy, including additional absorption previously attributed to bound intervalley biexcitons[55]. These correlations are not treated explicitly in our model, but are represented through a phenomenological valley-dependent susceptibility. Their distinct spectral reshaping produces the complementary dynamics of the opposite-helicity focusing response, including its delayed onset on the high-energy side of the A exciton.

## Conclusion

We have shown that the transient focusing response of an atomically thin $WS_2$ lens directly inherits the nonequilibrium dynamics of its excitonic material resonance. Photoexcitation reshapes the complex excitonic response, producing a reversible focusing modulation whose sign reverses across the resonance. Our analysis shows that this behaviour is governed by the dispersive component of the photoinduced response and cannot be inferred from transient absorption alone. By accessing the valley degree of freedom, circularly polarised excitation further generates a transient focusing circular dichroism that vanishes within approximately 1 ps, as valley polarisation decays through intervalley scattering. Together, these results establish a direct connection between the spectral, temporal and valley properties of an excitonic resonance and the dynamic functionality of an atomically thin optical element. More broadly, they show that the optical function remains encoded by the nanostructure geometry, whereas the intrinsic dynamics of the constituent material resonance control its spectral, temporal and helicity-dependent response. Although the relative modulation depth is substantial, the absolute focusing efficiency of the present device remains below 0.1%, reflecting the limited scattering strength of a single atomic layer. This efficiency could be enhanced by increasing the excitonic optical response through material optimisation and strain engineering, or by enhancing light–matter interactions through coupling to nanophotonic resonances. This decoupling of geometrical design from excitonic-dispersion engineering offers a route towards a broader class of flat-optical platforms in which spatial functionality and ultrafast reconfigurability can be designed independently.

# Methods

**Fabrication of 1L-$WS_2$ ZPL.** Large-area exfoliation: $WS_2$ monolayers were exfoliated from bulk $WS_2$ single crystals (HQ Graphene) and transferred onto fused silica substrates using the gold-tape exfoliation method[56]. Briefly, a 100-nm-thick Au layer was evaporated onto a clean Si wafer (Nova Wafers) and subsequently coated with polyvinylpyrrolidone (PVP) to prevent contamination. Thermal-release tape (Nitto, RA95LS) was used to template-strip the Au layer from the Si substrate. The exposed Au surface was immediately brought into contact with a freshly cleaved $WS_2$ crystal surface and then peeled away to isolate a monolayer. The tape/PVP/Au/$WS_2$ stack was stamped onto the fused silica substrate. The thermal-release tape was removed by heating, and the PVP protective layer was dissolved in water. The Au layer was then removed using a mild gold etchant (KI/$I_2$), leaving the $WS_2$ monolayer intact. Finally, the sample was rinsed with water and isopropanol to obtain a clean $WS_2$ monolayer on fused silica. Sample fabrication: Global gold alignment markers were first patterned around the exfoliated $WS_2$ monolayer to locate homogeneous monolayer regions on the substrate, following the procedure described in refs. 36, 41. Suitable regions for patterning the atomically thin lenses were identified using an optical microscope. A double-layer electron-beam resist consisting of MMA E6 and PMMA 495 A4 was spin coated onto the $WS_2$ monolayer on fused silica at 2500 and 4500 rpm, respectively, for 60 s each. The sample was baked at 180 °C for 1 min prior to resist deposition and for 3 min after each resist layer. A conductive polymer (E-Spacer 300Z) was spin coated at 2000 rpm for 60 s, followed by 2 min at room temperature and baking at 110 °C for 5 min. The lenses were patterned by electron-beam lithography (Raith EBPG5200+ system, beam current = 10 nA, spot pitch = 10 nm, base dose = 600 µC $cm^{-2}$) using proximity effect correction. The E-Spacer was removed in deionized water for 1 min, and the resist was developed in a methyl isobutyl ketone:isopropanol (1:1) solution for 45 s, followed by two 15 s rinses in isopropanol. The exposed $WS_2$ was removed by argon plasma etching (Oxford PlasmaPro 80, RF power = 30 W, Ar flow rate = 50 sccm, pressure = 50 mTorr) for 20 s. The remaining resist was removed by immersion in acetone overnight.

**Reflectance and Photoluminescence measurements.** Spatially resolved photoluminescence (PL) measurements of the $WS_2$ lens were performed using a HORIBA LabRAM HR Evolution confocal Raman microscope with a 532 nm excitation laser. A 100× microscope objective was used for excitation and collection, with an incident laser power of 2 µW. The collected signal was dispersed by a 600 lines/mm grating and detected by an Andor CCD camera cooled to −58 °C. The sample was scanned using a motorized XY stage (Märzhäuser) over an area of 40 × 40 $µm^2$ with a step size of 400 nm. Reflectance measurements of unpatterned regions of the $WS_2$ monolayer were performed using a microscope-based spectroscopic reflectometer (Filmetrics F40). A 15× microscope objective and a 100 µm aperture were used for illumination and collection, yielding a measurement spot size of approximately 7 µm. Reflectance spectra were acquired from both the $WS_2$ monolayer and the bare fused silica substrate.

**Ultrafast measurements**. Ultrafast pump-probe microscopy was performed using an amplified Ti:sapphire laser system (Coherent Astrella) operating at a central wavelength of 800 nm, with a pulse duration of 80 fs and a repetition rate of 5 kHz. The 800 nm output was split into two arms. In the first arm, the pump pulses, ~ 10 nm FWHM, were generated using a home-built type-I noncollinear optical parametric amplifier (NOPA). The pump pulse passed through a motorized optical delay line to control the delay between the pump and the probe pulses. In the second arm, the probe pulses were obtained by spectrally filtering, using band pass filters of 10 nm FWHM, a white-light continuum generated by focusing the 800-nm fundamental beam into a YAG crystal. For the helicity-resolved measurements, achromatic quarter-wave plates were used to control the helicity of the pump and probe pulses. The pump pulse was focused by a lens onto the ZPL, with a focal spot diameter of 250 µm measured at $1/e^2$ of the peak intensity, illuminating the whole ZPL, while a telescope collimated the probe beam so that it covered the full diameter of the lens, with a $1/e^2$ intensity diameter of 600 µm. The focal plane of the ZPL was imaged using a 100× objective, a tube lens and a CMOS camera (Pixelink) set to a frame rate of 50 Hz. For B-exciton excitation, a long-pass filter at 550 nm was placed immediately before the CMOS camera to suppress residual pump light. For the excitation at A-exciton and probing at B-exciton, the NOPA was tuned to 620 nm and band-pass filters at 500 nm and 530 nm were used after the white-light continuum in combination with a short-pass filter at 600 nm. For the helicity-resolved measurements, a combination of band-pass filters, quarter-wave plate and linear polariser was used to suppress residual pump light. A mechanical chopper modulating the pump at 25 Hz provided alternating focal-plane images with and without the pump pulse. For the TA measurements, the whole white-light continuum was used as the probe. The objective, tube lens and CMOS camera were removed, and the white-light continuum was collected and directed to a spectrometer. The fluence was calculated by dividing the pulse energy by the beam area defined at $1/e^2$ of the peak intensity. Full details on the ultrafast modulation of the ZPL and the calculation and analysis of the normalised differential focusing efficiency are provided in Supplementary Notes S3, S4, and S5.

**Numerical modelling**. The ultrafast optical response of the 1L-$WS_2$ ZPL was modelled by combining a physics-informed description of the monolayer excitonic properties and full-wave electromagnetic simulations. The equilibrium $WS_2$ susceptibility was represented as a sum of Lorentzian contributions, with parameters fitted to the measured static optical response. This complex-valued susceptibility was used in a finite-element-method, full-wave model of the ZPL (implemented in COMSOL Multiphysics), using a two-dimensional transverse reduction of the experimental circular geometry, while maintaining the actual sequence and widths of the $WS_2$-covered and etched regions. To describe the photoexcited response, coupled rate equations were used to track the dynamics of exciton and carrier populations and the lattice temperature. These variables were then mapped phenomenologically onto transient changes in the exciton energies, oscillator strengths, and linewidths, accounting for exciton-, carrier-, and lattice-mediated optical nonlinearities. The coupling parameters were constrained and fitted against transient absorption measurements of the 1L-$WS_2$ ZPL, providing the time- and wavelength-dependent permittivity modulation $\Delta\chi(\lambda,\tau)$, which was subsequently used as input to the same full-wave model to calculate the nonequilibrium focusing behaviour. The helicity-dependent response was finally obtained by extending this framework to valley-resolved exciton populations and valley-dependent excitonic permittivity. Full details on our modelling framework are provided in Supplementary Notes S2, S6, and S7.

## Data availability

The data that support the findings of this study have been deposited in the Zenodo repository (DOI: 10.5281/zenodo.25716213) and will be made publicly available upon publication of the peer-reviewed article.

## Acknowledgements

M. Maimaris acknowledges the European Union’s Horizon Europe research and innovation program under the Marie Skłodowska-Curie Action SPERAPHOUS HORIZON-MSCA-2024-PF-EF grant agreement no. 101210014. A.S. acknowledges the European Union’s Horizon Europe research and innovation program under the Marie Skłodowska-Curie Action PATHWAYS HORIZON-MSCA-2023-PF-GF grant agreement no. 101153856. M. Maiuri acknowledges financial support from the ERC-StG ULYSSES grant agreement no. 101077181 funded by the European Union. Views and opinions expressed are however those of the author(s) only and do not necessarily reflect those of the European Union or the European Research Council. Neither the European Union nor the granting authority can be held responsible for them. Part of this work was performed at the Stanford Nano Shared Facilities (SNSF), supported by the National Science Foundation under award ECCS-2026822. M.L.B. and J.P.B. acknowledge funding from an ARO MURI: N-Dimensional (ND) Space-Time Metamaterials.

## Author information

Correspondence to: brongersma@stanford.edu, margherita.maiuri@polimi.it

These authors contributed equally: M. Maimaris, A.S., and Q.L.

## Author contributions

M. Maimaris, Q.L., G.S., G. Cerullo, M.L.B. and M. Maiuri conceived the study. M. Maimaris designed and performed the ultrafast measurements with support from M.A. and analysed the experimental data, under the supervision of M. Maiuri and G. Cerullo. A.S. developed the theoretical framework and performed the numerical modelling with support from G. Crotti, under the supervision of G.D.V. Q.L. designed and fabricated the lenses with support from J.P.B., under the supervision of M.L.B. F.L. contributed to the provision of the $WS_2$ materials. G.S., G.D.V., G. Cerullo, M.L.B. and M. Maiuri contributed to the interpretation of the results. M. Maimaris, A.S. and M. Maiuri wrote the original draft of the manuscript. All authors discussed the results and contributed to the revision of the manuscript.

## Ethics declarations

The authors declare no competing interests.

## Supplementary information

Supplementary Notes S1-S7, Supplementary Figures S1-S26, Supplementary Movies 1-2.